\documentclass[conference]{IEEEtran}
\IEEEoverridecommandlockouts
\usepackage{graphicx}
\usepackage{placeins}
\usepackage{hyperref}
\usepackage{slashbox}
\usepackage{amsmath}
\usepackage{pifont}
\usepackage{float}
\usepackage{array}

\usepackage{tikz}

\newcommand\preprintnotice{%
  \begin{tikzpicture}[remember picture,overlay]
    \node[anchor=north,yshift=-8pt,font=\footnotesize\sffamily,align=center]
      at (current page.north)
      {Preprint. Submitted to IEEE for possible publication.};
  \end{tikzpicture}%
}
\usepackage{pgfplots}

\usetikzlibrary{arrows.meta, positioning, shapes, calc}

\usepackage{multirow}

\usepackage{multicol}
\usepackage[per-mode=symbol]{siunitx}
\usepackage{comment}
\usepackage{siunitx}

\usepackage{siunitx}
\usepackage{url}

\usepackage{amsmath,amsfonts} 
\usepackage{algorithmic}
\usepackage{textcomp}
\usepackage{xcolor}

\usepackage{graphicx}
\usepackage{subcaption}
\usepackage{cleveref}
\usepackage{lipsum}

\def\BibTeX{{\rm B\kern-.05em{\sc i\kern-.025em b}\kern-.08em
    T\kern-.1667em\lower.7ex\hbox{E}\kern-.125emX}}
\begin{document}

\title{A Multi-Node Performance Evaluation\\ of Shared Edge AI Inference}

\makeatletter
 \newcommand{\newlineauthors}{%
   \end{@IEEEauthorhalign}\hfill\mbox{}\par
   \mbox{}\hfill\begin{@IEEEauthorhalign}
 }

\makeatother

 \author{\IEEEauthorblockN{Raphael Walcher, Dragi Kimovski, Kurt Horvath}
 \IEEEauthorblockA{\textit{Institute of Information Technology} \\
 \textit{University of Klagenfurt}\\
 Klagenfurt, Austria \\
 {name}.{surname}@aau.at}
 }





\maketitle

\preprintnotice

\begin{abstract}
Edge-based Artificial Intelligence (AI) enables latency-sensitive applications by moving inference closer to data sources. While previous studies have demonstrated the feasibility of inference offloading for individual edge devices, the scalability of shared inference resources under concurrent workloads remains insufficiently understood. This paper experimentally evaluates a multi-node Edge AI architecture in which three roadside units (RSUs) concurrently offload object detection sharing a Zone Processor (ZP) connected through Wi-Fi 6E.
 A comprehensive experimental campaign comprising 648 parameter configurations investigates the impact of AI model complexity, capture frame rate, image encoding, and multi-node contention on throughput, latency, and system scalability.
The results demonstrate that inference offloading consistently outperforms local execution on resource-constrained RSUs, reducing end-to-end latency by up to two seconds for computationally demanding models. Throughput analysis further reveals model-dependent computational saturation limits of approximately 18~FPS, 9~FPS, and 3~FPS aggregate throughput for YOLOv5n, YOLOv5s, and YOLOv5m, respectively. Latency component analysis shows that inference execution and the resulting queue waiting account for more than 95\% of the end-to-end latency, whereas transmission contributes only a small and nearly constant fraction. These findings establish model complexity and shared inference capacity, rather than communication latency, as the dominant factors governing the performance and scalability of shared Edge AI deployments.

\end{abstract}


\maketitle

\setlength{\abovedisplayskip}{4pt}
\setlength{\belowdisplayskip}{4pt}
\setlength{\abovedisplayshortskip}{4pt}
\setlength{\belowdisplayshortskip}{4pt}

\section{Introduction}\label{sec:Introduction}
\noindent Urban environments increasingly rely on intelligent traffic monitoring systems to support time-critical applications such as incident detection, congestion management, and adaptive traffic control. These applications require continuous processing of visual sensor data while maintaining strict end-to-end latency constraints. Traditional cloud-centric architectures provide virtually unlimited computational resources but suffer from communication delays caused by the physical separation between distributed sensors and centralized data centres, limiting their applicability for real-time traffic monitoring~\cite{chen_edge_2021,horvath_enhancing_2025, horvath_scarey_2025}.

Edge computing addresses these limitations by moving computation closer to the data source, enabling computationally constrained Internet of Things (IoT) devices to offload AI inference to nearby edge infrastructure instead of distant cloud resources~\cite{shi_edge_2016,kimovski_cloud_2021}. Consequently, Edge AI has become a key architectural component of intelligent transportation systems and smart city applications, where low-latency perception directly influences operational responsiveness~\cite{taleb_mobile_2017,horvath_enhancing_2025}.

Previous work has established that localized Wi-Fi networks provide sufficient communication performance for geographically bounded Edge AI deployments~\cite{garcia2018wireless,carrascosa2024performance,huerta2023long}. In particular, previous work demonstrated that offloading from computationally constrained Roadside Units (RSUs) to a nearby Zone Processor (ZP) achieves near real-time performance and that communication contributes only a minor fraction of the overall latency budget~\cite{walcher_wi-fi_2025}. Once the communication bottleneck has been largely eliminated, however, our research focus shifts towards scalability. 
Rather than asking whether Edge AI offloading is feasible, it becomes necessary to understand which system components dominate latency and ultimately determine the scalability of shared Edge AI deployments.
In practical smart city deployments, a single edge server rarely serves only one sensor. Instead, multiple RSUs simultaneously compete for the same inference resource. Under these conditions, the computational complexity of the deployed AI model affects not only the execution time of an individual inference request but also the waiting time experienced by every competing node. Longer inference times reduce the effective throughput of the shared edge server, increase queue contention, and eventually define the operational limits of the entire deployment. We therefore hypothesize that, once communication latency is sufficiently small, \emph{AI model complexity becomes the primary design parameter governing latency, throughput, and scalability in multi-node Edge AI deployments.}

Although object detection on edge hardware has been extensively investigated ~\cite{rodriguez-rangel_analysis_2022,zhang2022real,maity2021faster,bin_zuraimi_vehicle_2021}, existing work predominantly evaluates isolated single-node deployments by exploiting offloading across the edge--cloud continuum. Likewise, research on wireless connectivity primarily studies whether technologies such as Wi-Fi or 5G provide sufficient bandwidth and latency for Edge AI applications \cite{chen_edge_2021,taleb_mobile_2017,deng2020ieee}. Less attention has been paid to multi-node deployments in which several edge devices compete horizontally within the same network area for a shared inference resource. Under these conditions, queue contention fundamentally changes system behavior, making it unclear how AI model complexity propagates through shared inference resources and where the practical scalability limits of such deployments lie.

To address this gap, this paper presents a systematic evaluation of a multi-node Edge AI offloading architecture in which three RSUs share a single ZP connected through a localized Wi-Fi network. By executing matched local and offloaded experiments across varying AI model complexities and workload intensities, we isolate the influence of model selection on end-to-end latency, queueing behavior, throughput, and scalability. Rather than evaluating networking performance in isolation, our objective is to identify the dominant factors governing latency in shared Edge AI systems, quantify their operational limits, and derive practical deployment guidelines.




The main contributions of this paper are:

\begin{itemize}
    \item We present a systematic evaluation framework for multi-node Edge AI offloading in which multiple constrained RSUs share a common inference resource (ZP).

    \item We demonstrate that, once low-latency Wi-Fi connectivity is established, computational demand rather than communication overhead dominates end-to-end latency.

    \item We characterize how AI model complexity propagates through shared inference resources, creating queue contention, throughput ceilings, and defining the operational limits of multi-node Edge AI deployments.

    \item We derive practical deployment recommendations for AI model selection under different latency requirements in shared Edge AI infrastructures.
\end{itemize}

The remainder of this paper is organized as follows. Section~\ref{sec:relatedWork} reviews the state of the art in Edge AI, wireless connectivity, and edge inference benchmarking, motivating the research gap addressed by this work. Section~\ref{sec:Method} introduces the formal system model and latency formulation. Section~\ref{sec:architecture} presents the proposed multi-node Edge AI framework and its implementation. Section~\ref{sec:EvaluationDesign} describes the experimental methodology and evaluation parameters. Section~\ref{sec:Results} discusses the experimental results, while Section~\ref{sec:Conclusion} concludes the paper and outlines future research directions.

\section{Related Work}\label{sec:relatedWork}
\noindent This work connects the intersection of three research areas: edge computing for smart city applications as a use case, wireless connectivity for distributed IoT deployments, and object detection on constrained edge hardware.
We survey representative work in each and identify the gap that motivates the multi-node evaluation.


\subsection{Edge Computing in the Smart City}

The case for moving computation closer to the data source is well-established.
Mobile Edge Computing (MEC) is widely framed as the architectural answer to latency demands in real-time video analytics and vehicular communication~\cite{chen_edge_2021}, an analysis that assumes 5G as the transport layer throughout.
Taleb et al.~\cite{taleb_mobile_2017} follows this assumption: while 5G suits wide-area, high-mobility services, local services with bounded geographic scope can instead be served by lower-cost wireless technologies.
Horvath et al.~\cite{horvath_enhancing_2025} make this latency requirement concrete, defining end-to-end bounds for AI-based traffic safety and showing that traffic monitoring cannot tolerate the unpredictability of cloud round-trips.

Together, these works converge on the shared principle that compute belongs at the strict edge for latency-critical urban workloads~\cite{kimovski_cloud_2021}. They primarily establish \emph{where} computation should be placed, not how shared Edge AI infrastructures behave once multiple devices compete for the same computational resources, where contention and queueing fundamentally alter latency characteristics.

\subsection{Wireless Connectivity for Edge IoT}

If compute is to sit at the strict edge, the transport connecting it to devices matters just as much as its placement.
Wi-Fi has emerged as a viable candidate, though early evidence was mixed: Garcia et al.~\cite{garcia2018wireless} identify 2.4~GHz congestion as a recurring obstacle for urban IoT deployments, a finding that predates the widespread adoption of the 5/6~GHz bands.
More recent standards address this directly. IEEE~802.11be (Wi-Fi~7) introduces Multi-Link Operation (MLO) as a principal mechanism for higher throughput and lower contention~\cite{deng_ieee_2020}, and for streaming workloads this translates into measurable latency reductions~\cite{carrascosa2024performance}.
Wi-Fi's infrastructural role also extends well beyond conventional indoor scenarios~\cite{huerta_long-distance_2023}, supporting the case that it is not merely a fallback for 5G but a viable primary option for geographically constrained services such as a single intersection.

The present work uses Wi-Fi~6E; the question of how emerging Wi-Fi~7 features or 6G \cite{horvath_6g_2025} might alter the bottleneck profile is deferred to future work.

\subsection{Object Detection for Traffic Monitoring}

Real-time object detection on edge hardware has converged around the YOLO family~\cite{khanam_what_2024}.
Rodriguez-Rangel et al.~\cite{rodriguez-rangel_analysis_2022}, Zhang et al.~\cite{zhang_real-time_2022}, and Maity et al.~\cite{maity2021faster} each evaluate YOLO variants for vehicle detection and traffic monitoring, with YOLO consistently emerging as the most practical choice under inference latency constraints.
Bin Zuraimi and Kamaru Zaman~\cite{bin_zuraimi_vehicle_2021} extend this to combined detection and tracking pipelines.
Alqahtani et al.~\cite{alqahtani_benchmarking_2025} provide a systematic cross-device benchmark of YOLOv8 and SSD variants across Raspberry Pi and Jetson hardware, confirming a consistent trade-off: lighter models offer faster inference at the cost of detection accuracy, while heavier variants approach the compute ceiling of constrained hardware.
Although these studies provide valuable insight into the computational characteristics of modern object detectors, they evaluate inference on isolated devices. Consequently, they cannot explain how model complexity affects latency once multiple edge devices share the same inference server.
\begin{figure*}
    \centering
    \begin{subfigure}[t]{\columnwidth}
        \centering
        \vspace{0pt}
        \includegraphics[width=0.85\textwidth]{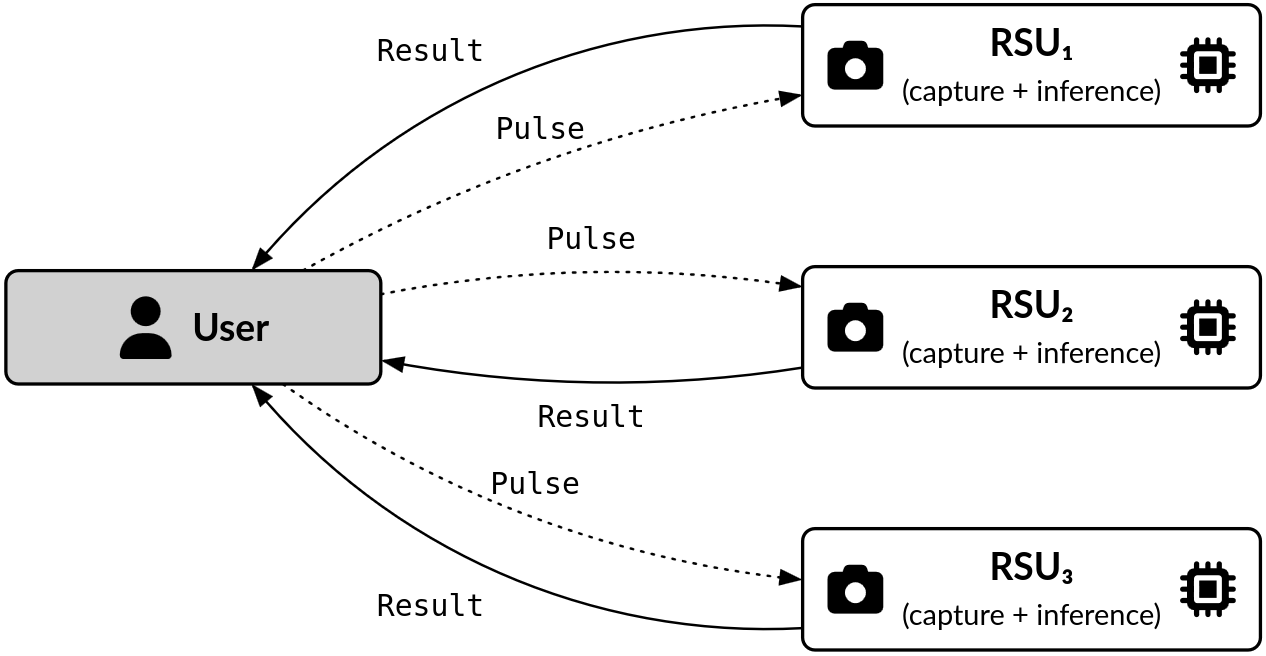}
        \caption{Local Inference Mode (LIM)}
        \label{fig:overview_lim}
    \end{subfigure}\hfill
    \begin{subfigure}[t]{\columnwidth}
        \centering
        \vspace{-19pt}
        \includegraphics[width=1\textwidth]{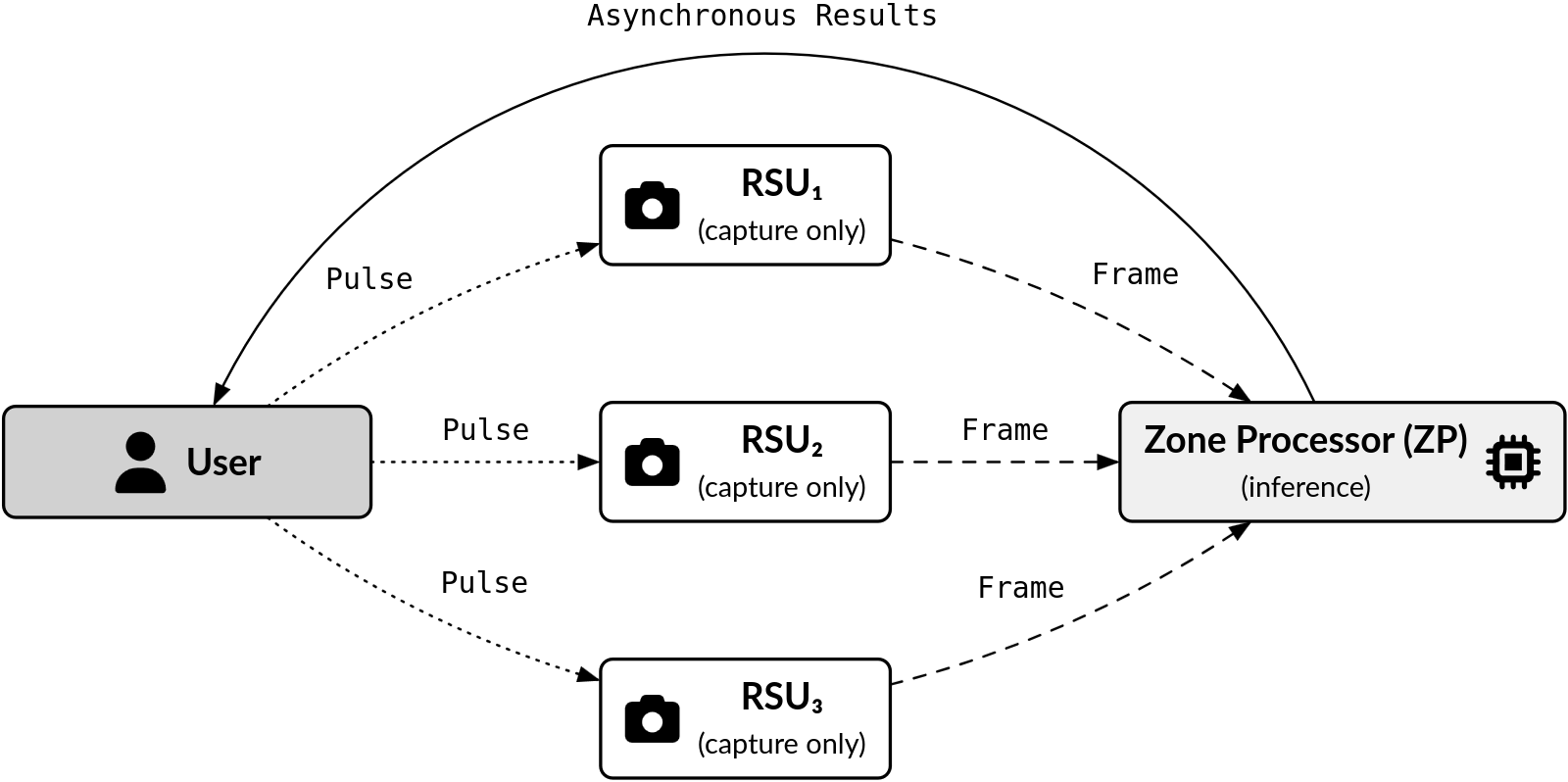}
        \caption{Remote Inference Mode (RIM)}
        \label{fig:overview_rim}
    \end{subfigure}

\caption{Network deployment topologies evaluated in this work. In Local Inference Mode (LIM), inference is executed locally on each RSU, whereas in Remote Inference Mode (RIM), all RSUs offload inference to a shared ZP.}
    \vspace{-4mm}
    \label{fig:overview}
\end{figure*}

\subsection{Edge Inference Benchmarking on Constrained Hardware}

Benchmarking AI inference on constrained edge hardware is an active research direction.
Tung et al.~\cite{tung_evaluation_2025} evaluate inference workloads on popular single-board computers, demonstrating that even modest inference tasks rapidly saturate the compute capacity of constrained hardware.
Hakani and Rawat~\cite{hakani_edge_2024} benchmark YOLOv9 on the NVIDIA Jetson Nano, reporting concrete latency and throughput envelopes that illustrate both the gains hardware acceleration unlocks and the hard ceiling that even accelerated nodes reach under sustained load.
Nevertheless, these benchmarks remain single-device evaluations and therefore cannot quantify the queueing behavior, contention effects, or throughput limits that emerge in shared multi-node Edge AI deployments.

\subsection{Research Gap}
Existing research has demonstrated that edge computing enables low-latency AI services, that modern Wi-Fi networks provide sufficient communication performance for localized deployments, and that object detection models offer different trade-offs between computational complexity and detection accuracy. Edge AI offloading further improves the utilization of computational resources by enabling multiple constrained sensing devices to share a common inference platform instead of requiring dedicated acceleration hardware at every node. These aspects have largely been studied independently.

The present work addresses this gap through a systematic empirical evaluation of a $1:many$ edge offloading architecture.
We varied pre-trained models, frame rate, and the number of concurrent RSUs across a wide range of parameter configurations.
This allowed us to characterize the throughput ceiling, identify a structural scheduling fairness problem, and provide operational deployment boundaries.

\section{Methodology}\label{sec:Method}
\noindent We model a monitoring deployment in which $k$ RSUs, each associated with one camera, process captured frames through an object detection pipeline under real-time constraints. Prior work established that offloading from a constrained RSU to a more capable ZP is viable in a single-node setting~\cite{walcher_wi-fi_2025}. Extending this architecture to multiple RSUs introduces contention for the shared inference resource, fundamentally changing the system behavior. Therefore, we formalize the $1\!:\!k$ offloading to systematically investigate how shared inference resources affect latency, throughput, and scalability.

\subsection{Network Deployment Topologies} \label{sub:systemTopologies}

The proposed architecture supports two network deployment topologies. The first, \textit{Local Inference Mode (LIM)}, is depicted in Figure~\ref{fig:overview_lim} and defines a set of RSU nodes $n$ deployed locally and denoted as:
\vspace{-1mm}
\begin{equation}
\label{eq1}
N^{loc}=\{n_0,n_1,\ldots,n_{k-1}\}. 
\end{equation}

\noindent Each RSU generates frames at a configurable Capture Frame Rate (CFR) $\lambda^{n_i}$ and returns results to the user. The locality in LIM means that frame capture and inference are applied exclusively at the same RSU node.  

The second topology, called \textit{Remote Inference Mode (RIM)}, adds a single ZP to the topology, which is denoted as $N^{rem}$. RIM provides a shared inference resource, the ZP, as depicted in Figure~\ref{fig:overview_rim}. Multiple RSUs acquire frames independently but share one ZP. The total aggregate frame arrival rate seen by the remote node is:
\vspace{-1mm}
\begin{equation}
\lambda_{\mathrm{total}} = \sum_{i=0}^{k-1} \lambda^{n_i}.    
\end{equation}

The concurrent access to the ZP also creates a need to organize RSUs' requests.

\subsection{Queuing Policy}

Conventional first-in first-out (FIFO) queuing maximizes throughput by preserving every submitted frame, but does so at the cost of accumulating stale data under sustained load~\cite{kaul_real-time_2012}.
In a traffic monitoring context as depicted in Section~\ref{sub:scenario}, processing an arbitrarily old frame is strictly worse than dropping it since a superseded frame no longer reflects the current traffic state and wastes compute cycles that could serve fresher data.
Kaul et al.~\cite{kaul_real-time_2012} formalize this principle via Age of Information (AoI), and Costa et al.~\cite{costa_age_2016} show that discarding stale packets outperforms FIFO preservation under congestion.
\begin{figure*}
\vspace{-4mm}
    \centering
    \begin{subfigure}[b]{\columnwidth}
        \centering
        \includegraphics[width=0.75\linewidth]{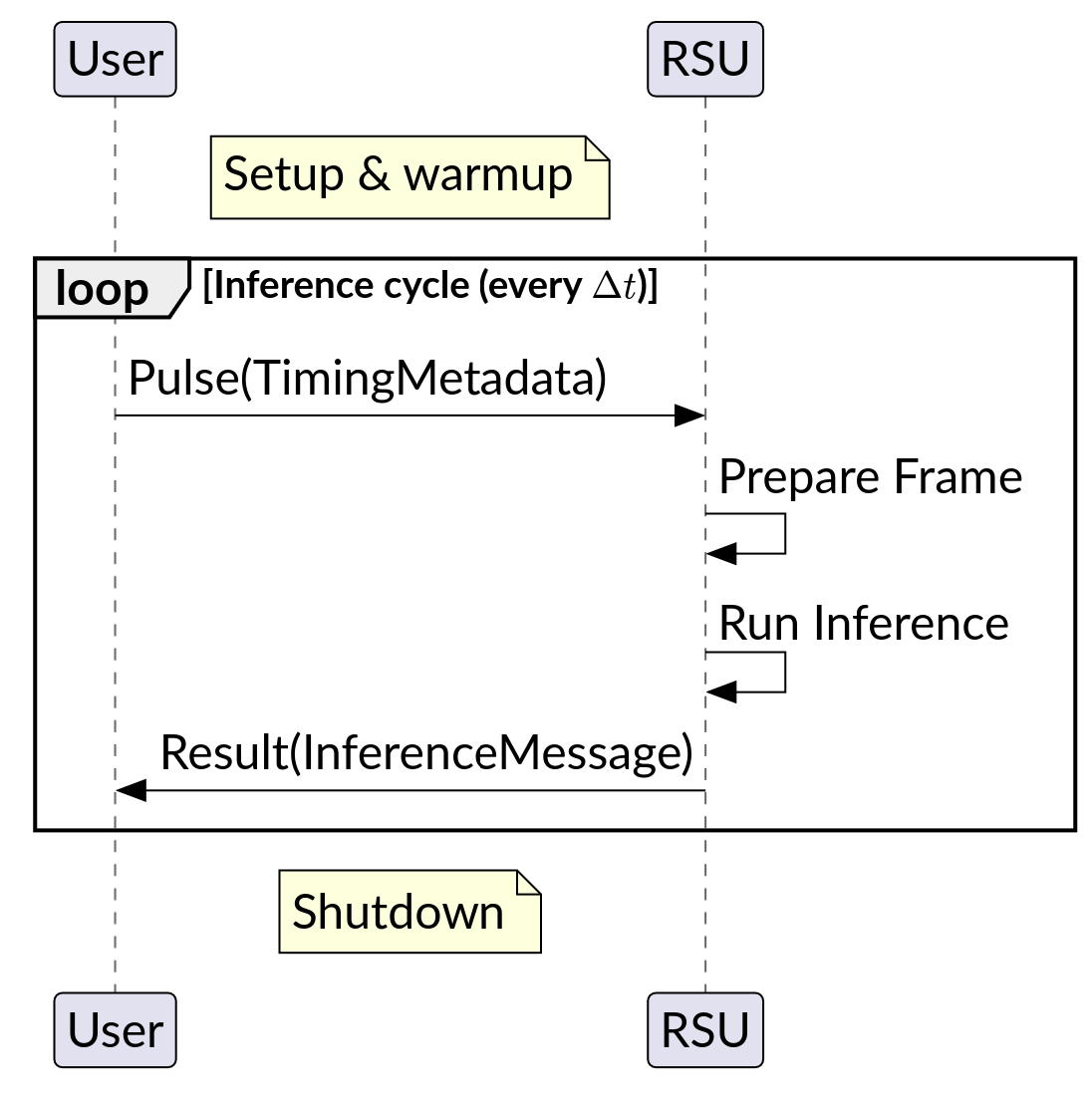}
        \caption{Local Inference Mode (LIM)}
        \label{fig:workflow_lim}
    \end{subfigure}
    \vspace{4pt}
    \begin{subfigure}[b]{\columnwidth}
        \centering
        \includegraphics[width=0.96\textwidth]{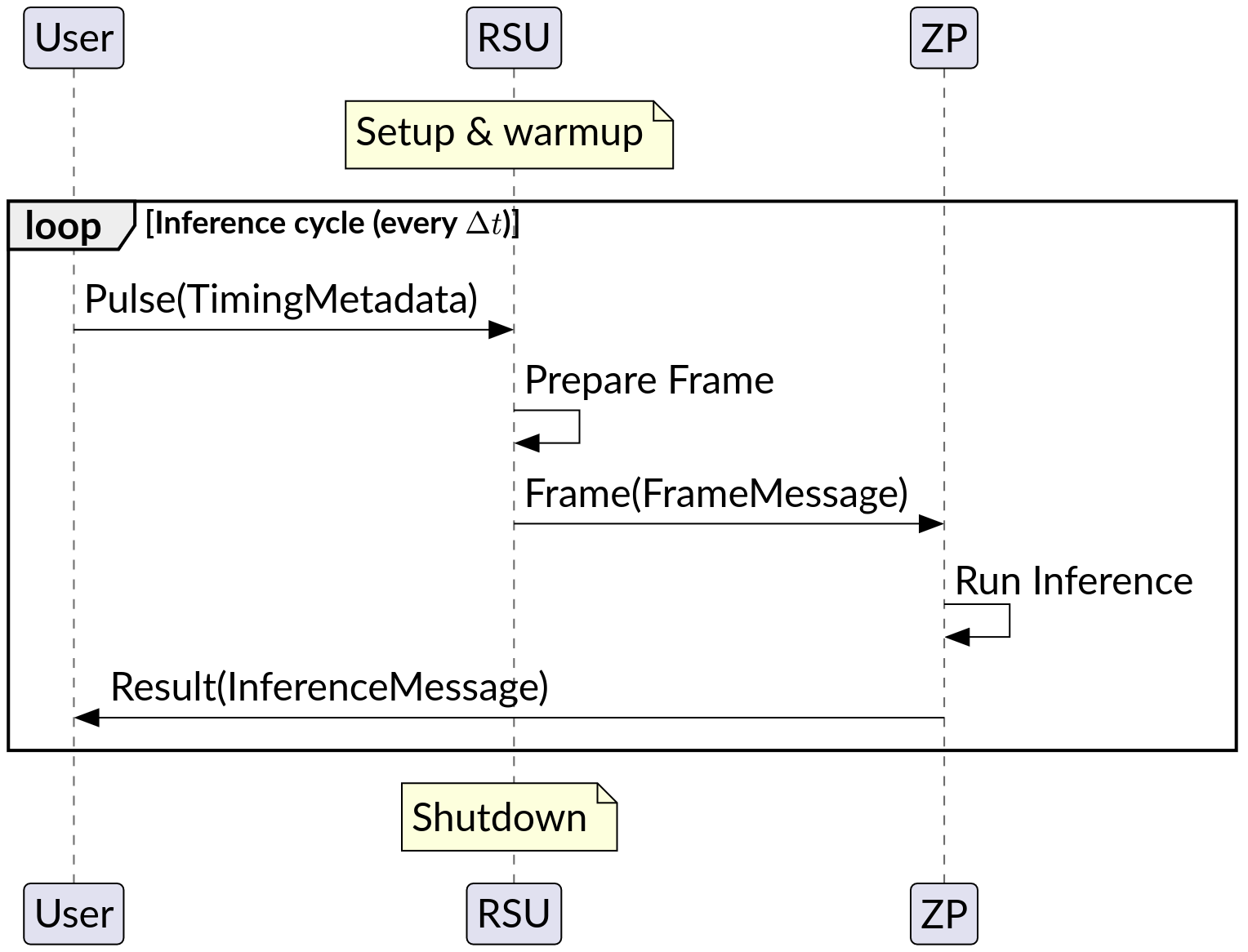}
        \caption{Remote Inference Mode (RIM)}
        \label{fig:workflow_rim}
    \end{subfigure}
\caption{Communication workflow during the Run phase for Local Inference Mode (LIM) and Remote Inference Mode (RIM). The setup and teardown phases are omitted for clarity. While LIM performs inference locally at the RSU, RIM forwards captured frames to the shared Zone Processor (ZP) before returning the inference result.}
    \vspace{-2mm}
    \label{fig:workflow}
\end{figure*}

Due to that, the ZP enforces a strict capacity-bounded queuing policy: rather than one global queue, it maintains $k$ distinct per-node queues, each with a maximum depth of exactly one frame:
\begin{equation}
\forall n_i \in N^{\mathrm{loc}} : Q_{\mathrm{size}}(n_i) = 1.
\end{equation}

If an RSU submits a new frame while its previous frame is still awaiting processing, the newer frame overwrites the older one. This guarantees that every inference result reflects the most current observable traffic state from each RSU.

\subsection{Capacity Constraint}\label{sub:capcityConstraint}
For the system to operate in time, the ZP's inference capacity must exceed the aggregate arrival rate $\lambda_{total}$.
Let $\mu_m$ denote the highest sustainable processing rate for an inference model $m$ (e.g., YOLOv5n, YOLOv5s, YOLOv5m) on the specific ZP hardware.
The capacity condition is defined as
\begin{equation}
    \mu_m \ge \lambda_{\mathrm{total}}.    
\end{equation}

If this condition is violated, incoming frames arrive faster than they can be processed.
Since each per-RSU queue holds only a single frame, new arrivals continuously overwrite pending ones, resulting in sustained frame replacement and reduced effective throughput across all connected nodes.

\subsection{Latency Composition}\label{sub:LatencyDecomp}
The total end-to-end latency $T_{\mathrm{E2E}}$ for a given frame $f$ is evaluated under both topologies defined in Section \ref{sub:systemTopologies}.

\subsubsection*{Remote Inference Mode (RIM)}
In the offloaded configuration, the RSU forwards the captured frame to the ZP.
The latency decomposes as
\begin{equation}
    T_{\mathrm{E2E}}(f) = T_{\mathrm{net}}^{\rightarrow} + T_w + T_i + T_{\mathrm{net}}^{\leftarrow},    
\end{equation}

where $T_{\mathrm{net}}^{\rightarrow}$ and $T_{\mathrm{net}}^{\leftarrow}$ denote forward and return network transmission delays, $T_i$ is the model inference time on the ZP, and $T_w$ is the queuing delay the frame experiences while the ZP processes submissions from competing nodes.

$T_w$ becomes a non-trivial latency component in the $1\!:\!k$ topology whose magnitude directly reflects contention for the shared inference resource and therefore serves as the primary indicator of system saturation.

\subsubsection*{Local Inference Mode (LIM)}

The RSU processes frames locally, eliminating network transfer
($T_{\mathrm{net}}^{\rightarrow}$, $T_{\mathrm{net}}^{\leftarrow}$) and,
absent contending RSUs, the queue delay ($T_w$). The latency thus reduces to
\begin{equation}
    T_{\mathrm{E2E}}(f) = T_i,    
\end{equation}

neglecting the constant capture and encoding overhead present in both modes.
LIM serves as the baseline against which RIM offloading performance is compared.

\subsection{Inference Models}

The evaluation uses three variants of the YOLOv5 object detection family~\cite{khanam_what_2024}, exported to ONNX format~\cite{bai_onnx_2019} and pre-trained on the COCO dataset~\cite{lin_microsoft_2015} for standard vehicle categories (car, truck, bus, motorcycle).
The variants represent distinct tiers of computational complexity:

\begin{itemize}
    \item \textbf{YOLOv5n} (nano): $\sim$1.9M parameters, 7.6~MB ONNX. Baseline for low-latency processing.
    \item \textbf{YOLOv5s} (small): $\sim$7.2M parameters, 28.8~MB ONNX. Moderate accuracy with higher compute cost.
    \item \textbf{YOLOv5m} (medium): $\sim$21.2M parameters, 84.8~MB ONNX. Highest detection fidelity but severe computational penalty.
\end{itemize}

Existing evaluation results~\cite{walcher_wi-fi_2025} on the identical RSU hardware indicate that \textit{heavier} variants exceed real-time processing limits when executed locally, making them ideal candidates for evaluating the offloading architecture where the ZP can absorb the additional compute.

\section{Architecture}\label{sec:architecture}
\noindent The system architecture consists of three logical entities: the RSUs ($N^{\mathrm{loc}}$), the shared ZP ($N^{\mathrm{rem}}$), and a controller that acts as the user and is responsible for experiment orchestration. Together, these components form a controlled platform for evaluating how shared inference resources behave under concurrent workloads.

\subsection{Scheduling Design}
Because the ZP can execute only a single inference task at any given time, concurrent frame submissions require explicit scheduling. The scheduler therefore arbitrates access to the shared inference resource using a static round-robin policy~\cite{silberschatz_operating_2018}. Each connected RSU is assigned a single-frame capacity-bounded queue consistent with the policy defined in Section~\ref{sec:Method}. This design assumes uniform arrival rates and constant inference times, under which round-robin distributes service evenly.

\subsection{Communication Workflow}
The workflow proceeds through three phases, which are also depicted in Figure~\ref{fig:workflow}:

\begin{itemize}
    \item \textbf{Setup:} The controller waits for all devices to announce via \texttt{Hello} messages, then locks the network and issues a \texttt{ConfigureExperiment} message with the operational parameters (model, mode, CFR). The ZP loads the model, performs a warm-up pass, and signals \texttt{ReadyToStart}.
    Using RIM topology, the ZP additionally waits for all RSUs to establish their dedicated payload channels before signaling readiness.
    \item \textbf{Run:} The controller broadcasts \texttt{BeginExperiment} and emits periodic \texttt{Pulse} messages carrying a \texttt{TimingMetadata} payload that traverses the pipeline as a chronological timestamp record.
    In LIM topology, the RSU executes inference locally and returns \texttt{Result} directly.
    In RIM, the RSU forwards \texttt{Frame} to the ZP over the dedicated channel; the ZP executes inference and returns \texttt{Result} to the controller.
    Each device appends timestamps to the \texttt{TimingMetadata} payload at granular events (reception, queue entry, inference start/end, dispatch), enabling the latency budget decomposition presented in Section~\ref{sec:Results}.
    \item \textbf{Teardown:} After the configured duration, the controller issues \texttt{Shutdown}.
    Models are flushed from memory and communication buffers are drained, guaranteeing a clean state for the next experiment.
\end{itemize}

\begin{figure}
    \centering
    \includegraphics[width=0.75\columnwidth]{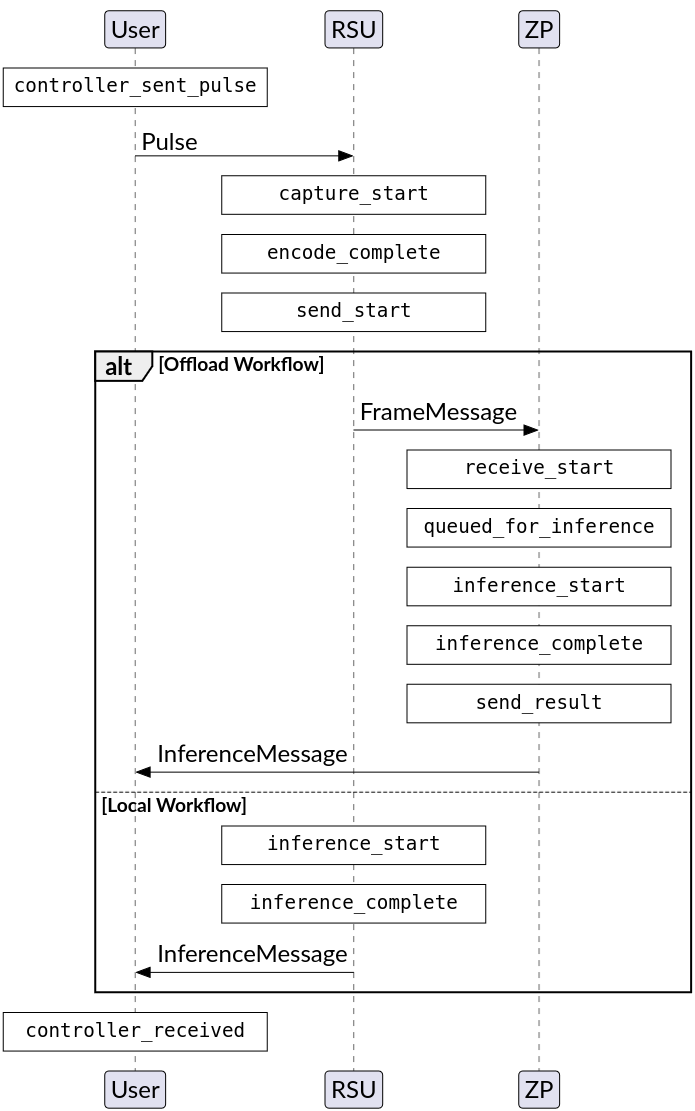}
\caption{TimingMetadata flow used for hierarchical latency measurement. Each participating component appends locally generated timestamps to the shared metadata structure, enabling end-to-end latency and its individual components to be measured without requiring clock synchronization between distributed devices.}
    \label{fig:timestamp_overview}
    \vspace{-4mm}
\end{figure}

\subsection{Time Measurement}\label{sub:timemeasurement}

Measuring end-to-end latency across physically distributed components is challenging because the participating devices operate on independent clocks. Rather than relying on clock synchronization protocols such as Network Time Protocol (NTP) or Precision Time Protocol (PTP), the proposed methodology follows a \emph{hierarchical relative time measurement} approach. The key principle is that timestamps are only compared within the component that generated them. Consequently, no timestamps originating from different devices are ever directly subtracted.

The measurement of a single inference request is illustrated in Figure~\ref{fig:timestamp_overview}. The controller initiates the workflow by transmitting a \texttt{Pulse} message and recording \texttt{controller\_sent\_pulse}. As the request progresses through the system, each participating component appends its locally generated timestamps to the shared \texttt{TimingMetadata} structure before forwarding the message. Once the inference result is returned via the final \texttt{InferenceMessage}, the controller records \texttt{controller\_received}, completing the measurement.

The overall end-to-end latency is therefore obtained entirely from the controller's clock,

\vspace{-4mm}
\begin{equation}
    T_{\mathrm{E2E}} = t_e - t_s,    
\end{equation}

where $t_s$ corresponds to \texttt{controller\_sent\_pulse} and $t_e$ to \texttt{controller\_received}. Since both timestamps originate from the same device, the end-to-end latency can be measured without clock synchronization.

The intermediate timestamps provide a hierarchical decomposition of this end-to-end latency. On the RSU, \texttt{capture\_start}, \texttt{encode\_complete}, and \texttt{send\_start} characterize image acquisition, encoding, and transmission. The inference execution itself is always represented by \texttt{inference\_start} and \texttt{inference\_complete}, regardless of where it is performed.

The deployment strategy only affects where these inference timestamps are generated. In LIM topology, \texttt{inference\_start} and \texttt{inference\_complete} are recorded on the RSU before the result is returned directly to the controller. When using RIM the RSU forwards the captured frame to the ZP, which additionally records \texttt{receive\_start}, \texttt{queued\_for\_inference}, and \texttt{send\_result}. These timestamps separate network transfer, scheduling delay, inference execution, and result transmission while preserving the same overall measurement methodology.

Finally, the inference result is always returned directly from the component performing the inference to the controller via the same \texttt{InferenceMessage}. Consequently, both deployment variants share an identical return path, ensuring that any observed latency differences are solely caused by the inference placement rather than the response path.

\subsection{Implementation}

The implementation extends the hybrid Rust/Python pipeline \cite{walcher_wi-fi_2025} with two fundamental changes required for multi-node operation.

\textbf{Unified runtime:} The pipeline was consolidated into a single Rust implementation built on the ONNX Runtime~\cite{bai_onnx_2019}.
The original hybrid architecture introduced process management overhead such as zombie processes, inter-process serialization, and divergent model execution paths which would have compounded unpredictably under multi-RSU contention.
A single-language, single-runtime stack guarantees that every node executes the identical ONNX model binary through the identical code path, eliminating a class of confounding variables and testing inconsistencies.

\textbf{Hardware migration:} The ZP was migrated from the NVIDIA Jetson Nano to an Intel N100-based Mini PC.
The Jetson's legacy software stack could not support the unified Rust/ONNX pipeline and was not able to properly support multiple RSUs.
The N100 is an x86 edge platform within a comparable cost and power envelope, trading GPU acceleration for software uniformity and modern toolchain compatibility.
The deployed hardware consists of:

\begin{itemize}
    \item \textbf{controller:} AMD Ryzen 7 6800U Mini PC, orchestrating experiments and collecting metrics.
    \item \textbf{ZP:} Intel N100 Mini PC, 16~GB RAM.
    \item \textbf{RSUs:} Three Raspberry Pi~4B units, 8~GB RAM each.
\end{itemize}

All devices connect via Wi-Fi~6E through a TP-Link Deco mesh router and run NixOS, guaranteeing identical software versions across the network.
Model weights and application code are provisioned on our GitHub repository \cite{walcher_rust_traffic_watch}.

\section{Evaluation Design}\label{sec:EvaluationDesign}
\noindent To characterize the behavior of the shared inference resource, we designed an evaluation that systematically stresses both deployment topology and computational demand.

\subsection{Parameter Space}

To isolate specific system bottlenecks, the evaluation spans a multidimensional parameter space totaling 648 experimental configurations using the following parameters:

\begin{itemize}
    \item \textbf{CFR:} the target CFR was scaled from 1 to 15 FPS, driving $\lambda_{\mathrm{total}}$ from 3 to 45 FPS.
    The primary objective is to locate the threshold at which the ZP transitions from steady operation into queue saturation and collapse.
    \item \textbf{Inference Model:} three YOLOv5 variants (nano, small, medium) representing distinct tiers of computational complexity, as detailed in Section~\ref{sec:Method}.
    \item \textbf{Image Resolution:} FHD (1920$\times$1080), HD (1280$\times$720), and Letterbox (640$\times$640).
    Since YOLOv5 natively processes 640$\times$640 inputs, higher resolutions force the ZP to downsample before inference, thereby increasing preprocessing overhead.
    \item \textbf{Codec and Compression Level:} JPEG, WebP (lossy), and PNG, each at three quality tiers: T1 (best), T2 (default), T3 (fast).
    Lossy quality parameters for JPEG and WebP were aligned (90, 75, 60 on the 0-100 scale); PNG zlib levels span the practically useful range (6, 3, 1) \cite{zlib_manual}. 
\end{itemize}


\begin{figure}[htbp]
    \centering
    \begin{subfigure}{0.45\columnwidth}
        \centering
        \includegraphics[width=\linewidth]{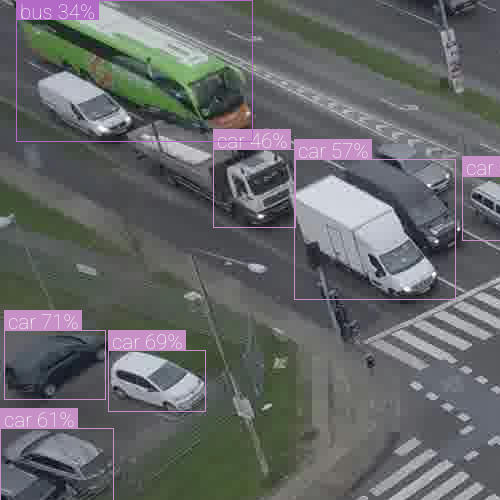}
        \caption{YOLOv5n, T1}
    \end{subfigure}
    \begin{subfigure}{0.45\columnwidth}
        \centering
        \includegraphics[width=\linewidth]{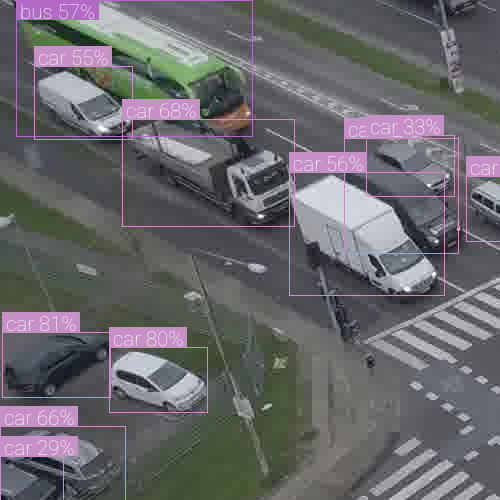}
        \caption{YOLOv5m, T1}
    \end{subfigure}

    \vspace{10pt}
    
    \begin{subfigure}{0.45\columnwidth}
        \centering
        \includegraphics[width=\linewidth]{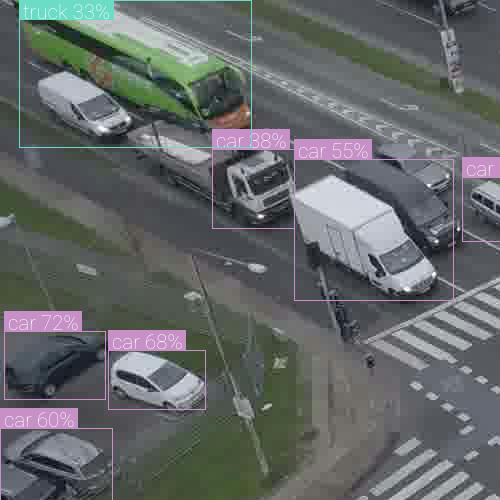}
        \caption{YOLOv5n, T3}
    \end{subfigure}
    \begin{subfigure}{0.45\columnwidth}
        \centering
        \includegraphics[width=\linewidth]{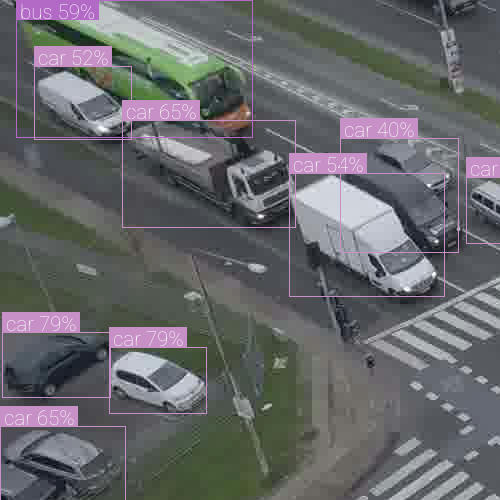}
        \caption{YOLOv5m, T3}
    \end{subfigure}
    
\caption{Representative object detection outputs for different YOLOv5 variants and compression quality tiers. The examples illustrate the qualitative impact of model complexity and image quality on the traffic monitoring scenario used throughout the evaluation.}
    \label{fig:model_tier_comparison}
    \vspace{-4mm}
\end{figure}

\subsection{Performance Metrics}

System performance is quantified using three empirical metrics:

\textbf{Dropped Frame Rate (DFR):} is the primary indicator of system failure.
A frame is dropped when it is overwritten in the capacity-bounded queue ($Q_{\mathrm{size}} = 1$) before being served:
\begin{equation}
\mathrm{DFR} = \frac{Z_{\mathrm{dropped}}}{Z_{\mathrm{total}}} \times 100\%,    
\end{equation}

where $Z_{\mathrm{total}}$ is the nominal frame count and $Z_{\mathrm{dropped}}$ the count overwritten before processing.

\textbf{On-Time Processing Rate (OTR):} is the complement of DFR, representing the percentage of frames successfully processed and returned:
\begin{equation}
    \mathrm{OTR} = 100\% - \mathrm{DFR}.    
\end{equation}

\textbf{Relative Performance Improvement (RPI):} quantifies the computational benefit of offloading compared to local execution under identical conditions:
\begin{equation}
\mathrm{RPI} = \frac{\mathrm{DFR}_{\mathrm{local}} - \mathrm{DFR}_{\mathrm{offload}}}{\mathrm{DFR}_{\mathrm{local}}} \times 100\%.    
\end{equation}

A positive RPI indicates offloading successfully circumvents local hardware constraints; an RPI at or below zero indicates network overhead or ZP saturation has erased the advantage.

Every parameter configuration is executed under both RIM and LIM topology, with each run lasting 60 seconds to establish a stable operational state.

\subsection{Scenario and Workload}\label{sub:scenario}

Each RSU is associated with a dedicated traffic camera that captures frames at a configurable CFR. Every captured frame is processed either locally (LIM) or offloaded to the shared ZP (RIM) for object detection.
The frame must be processed through the YOLOv5 object detection model to identify and count vehicles. As a reference for the use case itself and the parameter space, the impact of the inference model and compression level is depicted in Figure~\ref{fig:model_tier_comparison}.

Prior to execution, every source image was preprocessed offline into all evaluated combinations of resolution, codec, and compression quality. This eliminates runtime preprocessing overhead, ensuring that latency measurements exclusively reflect communication, scheduling, and inference execution.

\section{Results}\label{sec:Results}
\noindent The following experiments characterize the operational behavior of the shared Edge AI architecture under varying computational demand and workload. Unless stated otherwise, results are aggregated across image resolutions and compression settings, as previous work \cite{walcher_wi-fi_2025} and the efficiency analysis demonstrate that these parameters have only a minor influence on end-to-end latency. However, the complete set of results is provided in our GitHub repository \cite{walcher_rust_traffic_watch}.%

\subsection{Local Execution Baseline}
Local execution establishes the computational baseline against which the shared offloading architecture is evaluated. Each RSU sustained real-time processing only for YOLOv5n at $1$~FPS. Increasing either the frame rate or the model complexity rapidly exceeded the available computational resources. For example, YOLOv5s resulted in DFR above 80\%, while YOLOv5m exceeded 95\%, rendering both models unsuitable for real-time traffic monitoring. Since inference is performed independently on each RSU, multiple nodes do not influence each other's latency using LIM topology, and the end-to-end latency remains equal to the local inference time ($T_{\mathrm{E2E}} = T_i$). These results indicate that local execution is only feasible for lightweight models operating at very low frame rates, motivating the use of shared inference resources.

\subsection{Offloaded Throughput and Model-Dependent Limits}

Figure~\ref{fig:system_throughput} depicts the achieved throughput of the shared (ZP) under increasing aggregate workload. Offloading substantially extends the operating range compared to local execution. YOLOv5n sustained $5$~FPS per RSU ($15$~FPS aggregate) without dropped frames before saturating at approximately $18$~FPS aggregate throughput, whereas YOLOv5s remained drop-free only at $1$~FPS and saturated at approximately $9$~FPS. YOLOv5m, saturating at approximately $3$~FPS, exceeded the computational capacity of the shared inference resource for nearly all evaluated workloads.

\begin{figure}
    \centering
    \includegraphics[width=\columnwidth]{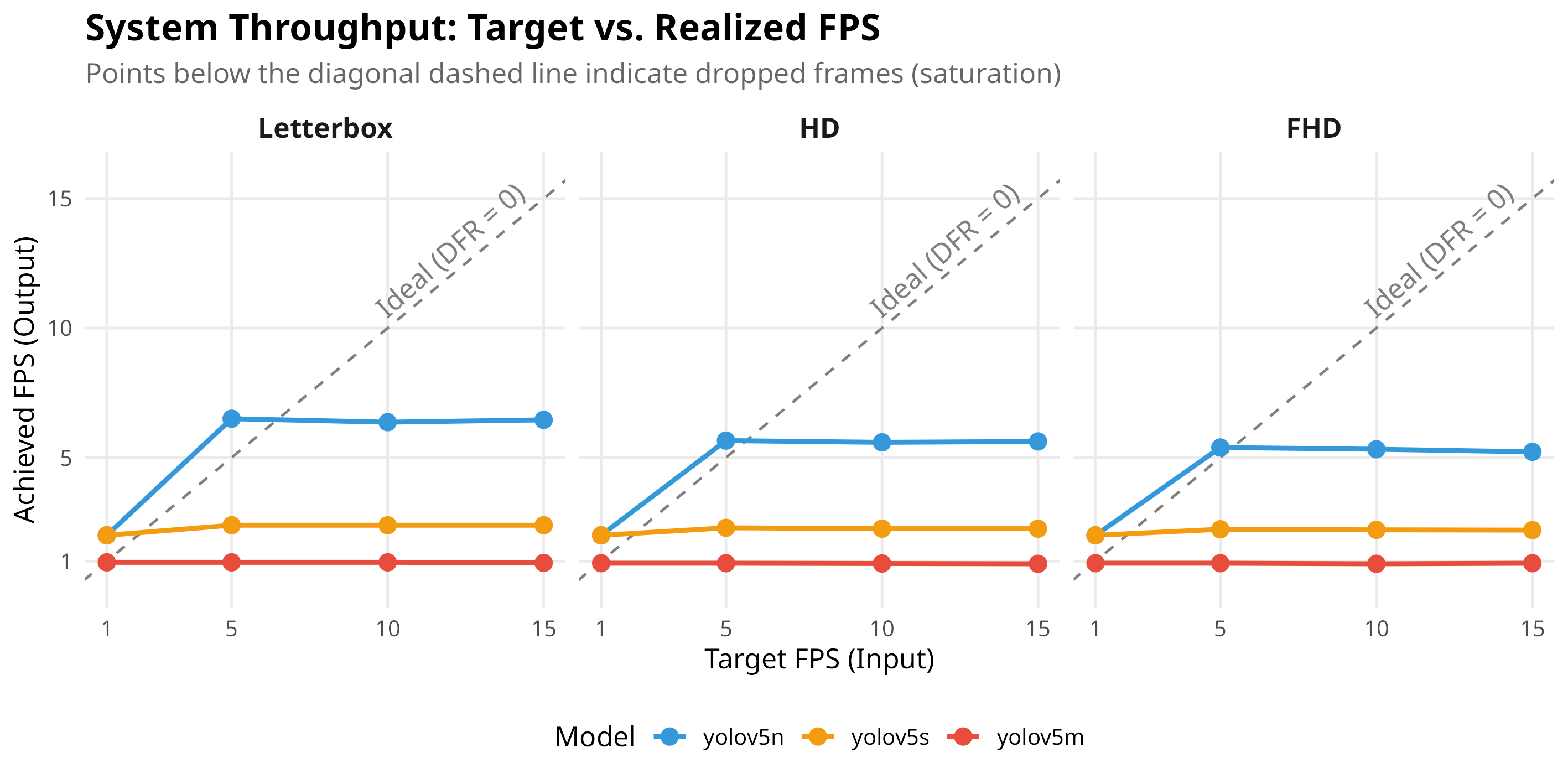}
    \caption{System throughput under multi-node offloading. Points below the diagonal indicate dropped frames. The throughput plateau reveals the computational saturation limit of the shared inference resource for each YOLOv5 variant.}
    \label{fig:system_throughput}
\end{figure}

Comparing the $k=1$ and $k=3$ deployments isolates the effect of contention. While the processing capacity of the (ZP) remains unchanged, the sustainable frame rate per RSU decreases proportionally as multiple nodes compete for the same inference resource.

Figure~\ref{fig:decision_matrix} depicts the end-to-end latency reduction achieved through remote inference compared to local execution.
\begin{figure}
    \centering
    \includegraphics[width=\columnwidth]{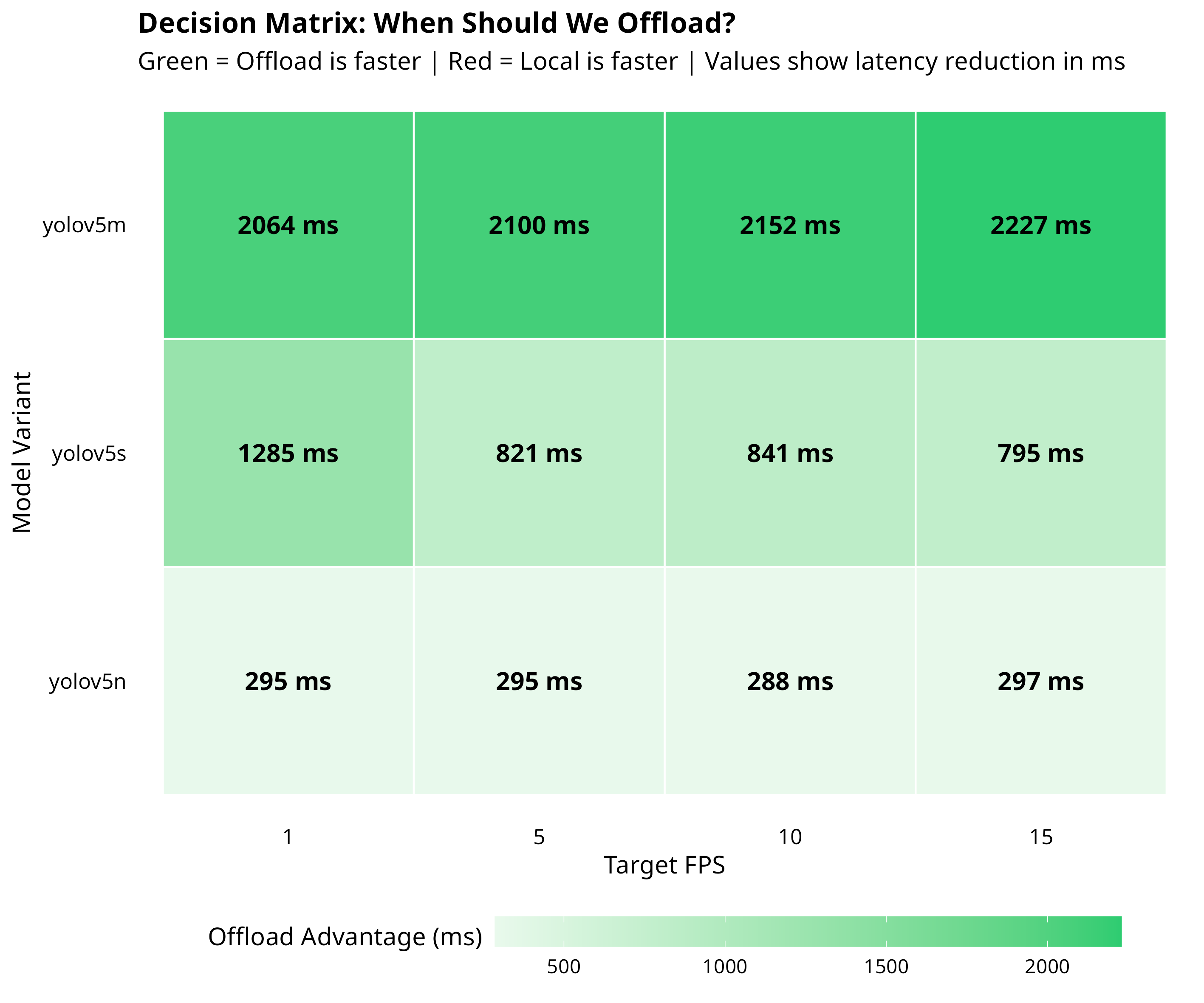}
    \caption{Latency reduction achieved through inference offloading compared to local execution. Darker cells indicate larger reductions in end-to-end latency.}
    \label{fig:decision_matrix}
    \vspace{-4mm}
\end{figure}
Remote inference consistently outperformed local execution across all evaluated configurations. The latency reduction increases with model complexity, ranging from approximately $297$~ms for YOLOv5n to more than $2$~s for YOLOv5m. These observations demonstrate that the expanded computational resources outweigh the additional communication latency introduced by offloading.

\begin{figure}
    \centering
    \begin{subfigure}[b]{\columnwidth}
        \centering
        \includegraphics[width=0.99\textwidth]{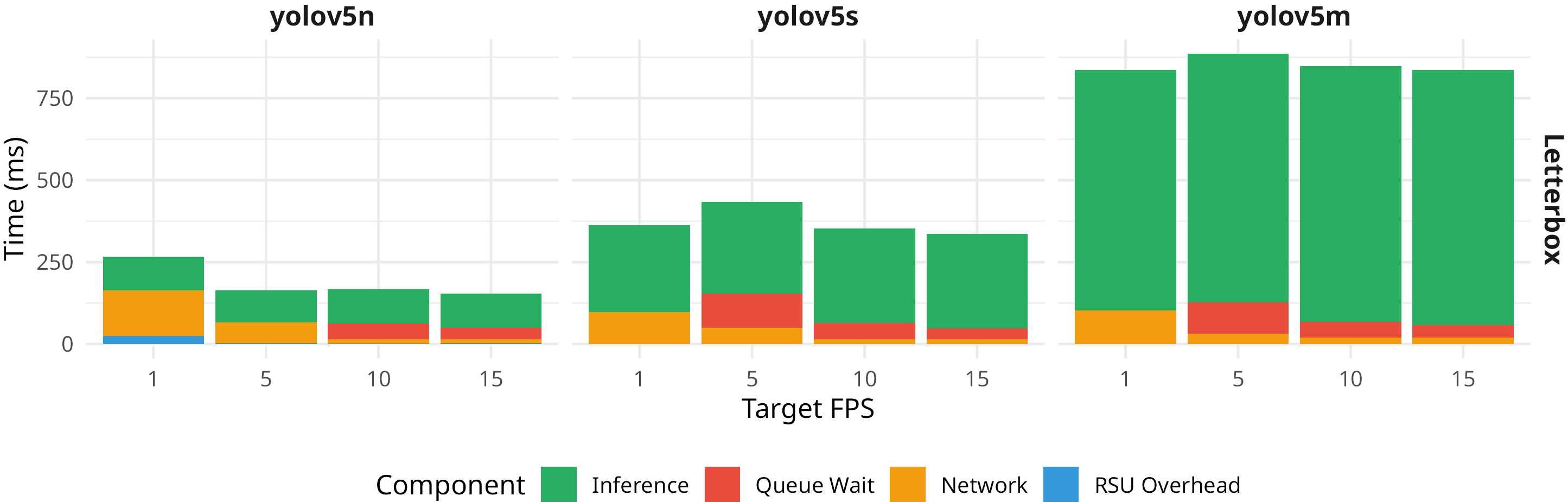}
        \caption{Single RSU, $k=1$}
        \vspace{+4mm}
        \label{fig:latency_decomp_1k}
    \end{subfigure}
    \vspace{0mm}
    \begin{subfigure}[b]{\columnwidth}
        \centering
        \includegraphics[width=0.99\textwidth]{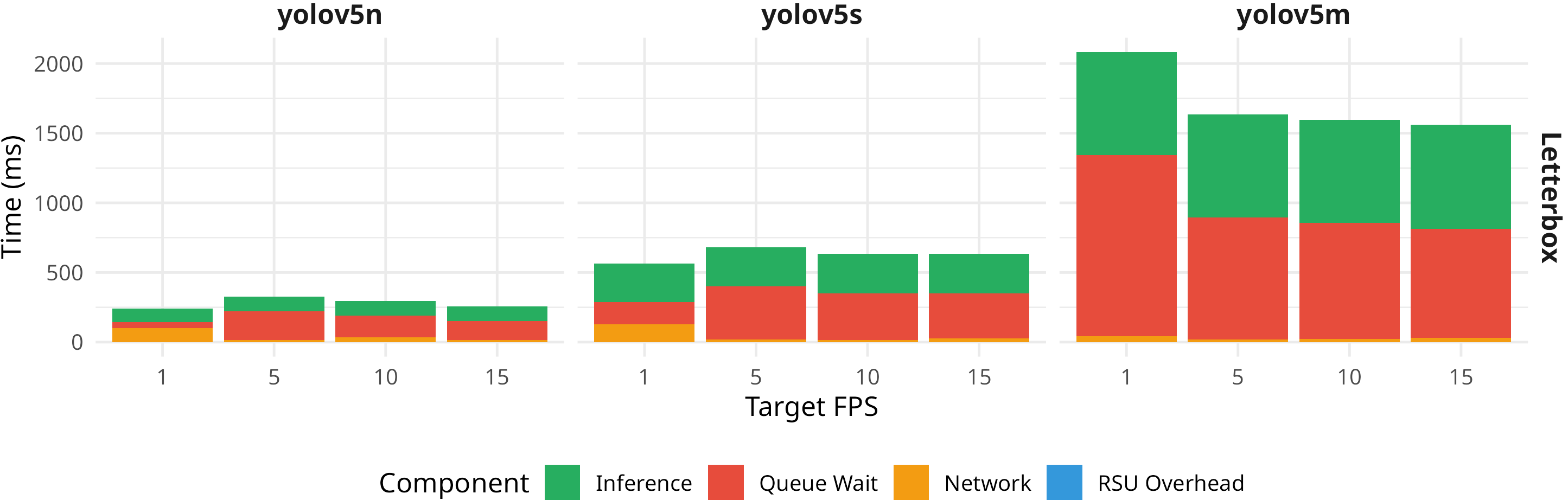}
        \caption{Multiple RSUs, $k=3$}
        \label{fig:latency_decomp_3k}
    \end{subfigure}
    \caption{Latency component analysis for single-node ($k=1$) and multi-node ($k=3$) inference offloading. Green denotes inference time, red queue waiting time, and orange network transmission.}
    \label{fig:latency_decomp}
    \vspace{-2mm}
\end{figure}

Finally, we observed an implementation-specific scheduling effect. Although requests are processed using a round-robin scheduler, TCP connection establishment introduces a persistent service-order bias, causing the last-connected RSU to experience approximately twice the queue waiting time of the first ($p<10^{-12}$).

\subsection{Latency Component Analysis}

Figure~\ref{fig:latency_decomp} compares the end-to-end latency of single-node ($k=1$) and multi-node ($k=3$) offloading by separating the contributions of inference, queue waiting, and network transmission. At 1~FPS, network transmission accounts for approximately 5--10~ms and remains nearly constant as the aggregate workload increases.

The comparison between Figures~\ref{fig:latency_decomp_1k} and~\ref{fig:latency_decomp_3k} highlights the impact of resource contention, which is strongly model dependent. Under $k=1$, inference dominates the latency budget and queue waiting remains negligible. Under $k=3$, YOLOv5n maintains a stable operating regime in which inference remains the primary latency contributor and queue waiting stays negligible. Increasing the model complexity to YOLOv5s approximately triples the inference time, causing queue waiting to increase rapidly as the aggregate workload approaches the computational limit. For YOLOv5m, inference exceeds $1$~s per frame, resulting in queue build-up even at the lowest evaluated frame rates.

Overall, inference execution together with the resulting queue waiting accounts for more than 95\% of the total end-to-end latency, while image loading, encoding, and Wi-Fi transmission remain nearly constant across all evaluated configurations. Since queue waiting arises directly from ongoing inference execution, reducing inference time not only accelerates individual requests but also shortens the waiting time experienced by competing RSUs. Consequently, model complexity is the dominant factor governing system latency in shared Edge AI deployments.

\section{Conclusion}\label{sec:Conclusion}
\noindent This paper evaluated a shared Edge AI architecture in which three RSUs offload object detection to a single ZP. Across 648 experimental configurations, the evaluation quantified the performance limits of multi-node inference offloading under varying workloads and AI model complexities.

The results demonstrate that inference offloading consistently outperforms local execution on resource-constrained RSUs, reducing end-to-end latency for the evaluated YOLOv5 models. However, the achievable throughput is fundamentally limited by the computational capacity of the shared inference resource. While YOLOv5n sustained up to 18~FPS aggregate throughput, heavier models reached saturation at substantially lower workloads, resulting in rapidly increasing queue waiting times.

Latency component analysis further revealed that the evaluated architecture is dominated by computation costs. More than 95\% of the end-to-end latency is attributable to inference execution and the resulting queue waiting, whereas Wi-Fi transmission contributes only a small and nearly constant fraction of the overall latency budget. Consequently, model complexity becomes the dominant factor governing latency, throughput, and scalability in shared Edge AI deployments.

These findings establish a foundation for future research on scalable shared Edge AI architectures operating under dynamic workloads and resource constraints.

\subsection{Future Work}

\noindent Future work will investigate adaptive scheduling strategies for shared inference resources and evaluate the architecture at larger scales using multiple ZPs. In addition, heterogeneous AI model deployment and dynamic model selection will be explored to balance inference quality and computational demand. Finally, the proposed architecture will be evaluated with next-generation AI models and wireless technologies such as 6G to follow the MEC paradigm and to assess its applicability to future Edge AI deployments.

\bibliographystyle{IEEEtran}
\bibliography{BibFile}
\end{document}